# A Limitation of Decomposition Analysis: Tempo Effects in Marital Fertility

**Author: Changin Jeon**

Department of Social Welfare / Applied Big Data, Sungkonghoe University
Email: ngc1275@naver.com

## Abstract

Decomposition analysis is widely used in demographic research to examine changes in fertility and the number of births by distinguishing the contributions of demographic factors. However, the interpretation of these contributions may be complicated by changes in the timing of demographic events, even when the decomposition itself is mathematically well defined. This study revisits the interpretive limitations of age-specific marital fertility discussed by Hirosima (2001, 2010) and extends the discussion to marital fertility by number of children. First, conventional fixed-factor decomposition and exact Shapley decomposition are applied to Korean demographic data for 2000–2024. Second, controlled cohort simulations are conducted to distinguish changes in the timing of marriage and births from changes in completed fertility and parity progression probabilities. The simulations demonstrate that changes in the timing of first births can generate positive contributions attributed to second- and higher-order marital fertility even when the corresponding completed parity progression measures remain unchanged. Furthermore, under certain circumstances, a positive contribution attributed to a birth-order-specific fertility rate can coexist with a decline in the corresponding cohort parity progression probability. These discrepancies persist in examples using exact Shapley decomposition. The findings illustrate that mathematical additivity and the disaggregation of demographic factors do not necessarily ensure the validity of behavioral interpretations of decomposition results. Rather than proposing a new adjustment method or estimating historical tempo effects in Korea, this study demonstrates a limitation that warrants consideration when interpreting fertility decomposition.

## 1. Introduction

In a previous preprint entitled <A Limitation of Decomposition Analysis: Uncertainty in Factor Hierarchy>, I examined the dependence of decomposition results on the parameterization and hierarchical organization of factors (Jeon, 2026a). I subsequently presented <Decomposition Analysis Using Harsanyi Dividends and Möbius Inversion: Hierarchy and Parameterization Uncertainty> at the 2026 Winter Conference of the Korean Statistical Society, where I discussed these methodological difficulties and proposed an approach to addressing them (Jeon, 2026b). The present study examines a different limitation of decomposition analysis. While reading the studies of Lee (2018, 2019, 2023) and Kye (2026), I became increasingly concerned about the implications of changes in the timing of demographic events for the interpretation of decomposition results, particularly those involving marital fertility. Marital fertility is an especially important indicator in the interpretation of fertility decomposition in East Asian societies, where marriage and childbearing remain closely associated and a large proportion of births occur within marriage. The interpretation of this indicator has also been a subject of personal interest to me since before I entered university. Approximately four years ago, while I was not in employment, I encountered the work of Lee (2019) and began to develop an interest in demographic decomposition analysis. Since then, I have sought advice from specialists and researchers, studied the relevant demographic and mathematical literature, and undertaken research of my own in an effort to understand and address the methodological difficulties associated with decomposition. Following my previous research on factor hierarchy and parameterization, the present preprint briefly examines another aspect of this broader research interest: the implications of tempo effects for fertility decomposition.

The decomposition of fertility change has a substantial research tradition in Korea. Lee (2018) examined changes in the total fertility rate between 2000 and 2016 by distinguishing the contributions associated with changes in the proportion of married women, marital fertility, and nonmarital fertility. Lee (2019) extended this approach to changes in the number of births and their future projections. More recently, Lee (2023) decomposed changes in the number of births in Korea between 1992 and 2021 into changes in the female population, the proportion married, the composition of married women by number of children, and parity-specific marital fertility rates. Kye (2026) further examined changes in fertility across household labor-income groups using Korean administrative data. These studies provide valuable empirical frameworks for understanding the demographic components of fertility decline in Korea. Nevertheless, their findings also motivate a methodological question concerning the interpretation of contributions attributed to marital fertility. The possible involvement of tempo effects in age-specific marital fertility is not a new observation. Hirosima (2001) demonstrated through simulations that the postponement of marriage can influence the contribution attributed to age-specific marital fertility even when completed marital fertility remains unchanged. Hirosima (2010) further investigated this problem and emphasized the composite nature of age-specific marital fertility arising from differences in marriage duration. Hirosima (2001) also recognized that the issue can be generalized to situations in which a later demographic event is conditional on the occurrence of an earlier event. The broader demographic literature has long distinguished the timing of childbearing from its eventual level. Bongaarts and Feeney (1998), for example, proposed an adjustment for the distortion of period fertility measures associated with changes in the mean age at childbearing. Their approach provides an important foundation for discussions of fertility tempo and quantum, although its assumptions and interpretation have also been subject to critical examination, including by Hirosima (2010).

In Korea, Kye, Yoo, and Choi (2022) discussed the limitations of age-based aggregate marital fertility indicators and adopted a marriage-duration-based approach. Their duration-based estimates indicated relatively stable marital fertility between 2005 and 2015, followed by a substantial decline. Their findings illustrate the importance of considering marriage duration when interpreting changes in marital fertility. Against this background, the studies of Lee (2018, 2019) and Kye (2026) motivate the question of whether the previously recognized interpretive limitations of age-specific marital fertility may also be relevant to empirical decompositions of Korean fertility. The study by Lee (2023) motivates an additional question. Even when marital fertility is disaggregated by the number of children already born, could the timing of preceding births influence the observed fertility rates of subsequent birth orders? For example, postponement of the first birth may alter the distribution of time since first birth among married women with one child. Consequently, the observed second-birth rate may change even if the underlying probability of eventually having a second child remains unchanged. Similarly, postponement of the second birth may influence observed third- and higher-order fertility. The present study investigates these possibilities through empirical decomposition and controlled cohort simulations. Exact Shapley decomposition is also employed to examine whether the interpretive problem persists when interactions between factors are fully allocated. The objective is not to demonstrate that previous empirical decompositions are incorrect, nor to propose a new method that removes tempo effects. Instead, the study examines a limitation of interpreting contributions attributed to period fertility rates as independent changes in completed reproductive behavior.

## 2. Data and Methods

### 1) Data sources and construction

The empirical analysis uses an age-specific demographic panel for Korea covering 2000–2024. The construction of this dataset was substantially inspired by Lee (2023), particularly the estimation of female populations by marital status and number of children through the combination of census information and demographic event counts. The principal data sources are summarized below.

**Table 1. Data sources used in the construction of the demographic panel**

| Data source | Reference years | Purpose |
| --- | --- | --- |
| Vital Statistics, annual birth microdata (Type A) | 2000–2024 | Births by maternal age, marital status, and birth order |
| Population Projections, female population by age as of July 1 | 1990–2026 | Benchmark for female population totals |
| Population and Housing Census, 2% microdata samples | 2000, 2005, 2010, 2015, 2020 | Population composition by marital status and parity |
| Vital Statistics, marriage and divorce data | 1990–2025 | Intercensal population estimation |

*Note:* The empirical decomposition is restricted to 2000–2024. The additional years in the source datasets were used in the broader data-construction process. The statistical sources were produced by Statistics Korea, now the Ministry of Data and Statistics.

Annual birth microdata were aggregated by maternal age, marital status, and birth order. Variable names were harmonized across years, and maternal ages recorded as continuous exact ages were converted to completed integer ages. Birth order was reconstructed from the recorded cumulative number of children born to the mother. Multiple births were counted at the individual-child level for birth-count decomposition, rather than treating each delivery as one birth. Records with missing birth-order information were excluded. Births with missing marital-status information were proportionally allocated according to the observed marital-status distribution within the corresponding year and age group. Records without a usable maternal age could not enter the age-specific analysis. The population denominator was constructed from projected mid-year female populations and the marital-status and parity distributions estimated from the Population and Housing Census. In each census year, weighted population shares were estimated from the 2% census microdata sample. Married women were defined as women currently having a spouse, while unmarried, divorced, and widowed women were classified as nonmarried. The number of children ever born was obtained by summing the reported numbers of sons and daughters:

- Nonmarried women
- Married women with no children
- Married women with one child
- Married women with two children
- Married women with three or more children

These five population states constituted the underlying demographic panel. Because some single-year age and parity cells were small, census composition estimates were smoothed using penalized multinomial logistic regression with second-difference penalties. The smoothing parameter was selected through generalized cross-validation. The resulting shares were combined with the projected female population totals. For intercensal years, the female population was advanced along cohort diagonals using annual marriage, divorce, and birth counts. Following the general approach of Lee (2023), marriage inflows were initially assigned to the childless married population, and divorce outflows were allocated under the assumption that divorce rates did not vary by parity within the corresponding age group. To account for the discrepancy between the projected population composition and the subsequent census benchmark, geometric correction factors were applied. If $X$ denotes the population estimate at the end of a five-year projection block and $Y$ the corresponding census-based estimate, the correction factor at the $n$-th year of the block is given by $(Y/X)^{n/5}$. Population state totals were reconciled with the corresponding projected female population totals. Because a subsequent census benchmark was not used in the construction of the post-2020 estimates, the population composition for 2021–2024 was estimated by forward projection from the 2020 benchmark.

This procedure necessarily involves approximation. In particular, assigning remarriages to the childless married population can lead to an overestimation of the childless population before correction. The correction ratio for this population in the 2005–2010 block was approximately 0.482, indicating considerable divergence between the uncorrected projection and the census benchmark. Differential mortality by marital status, widowhood, and international migration were not modeled as separate state-specific transitions. Changes in total age-specific population size were incorporated through normalization to the projected population totals. The constructed population stocks should therefore be regarded as demographic estimates rather than directly observed annual populations by marital status and parity. The main empirical analysis covers women aged 20–49. Single-year age data were retained, and five-year age groups were constructed by aggregating birth counts and population denominators before calculating rates. The distinction between the number of children born and the number of women experiencing a delivery is particularly relevant for multiple births. Consequently, the empirical birth-order-specific rates are interpreted as occurrence-to-population ratios used in demographic accounting, rather than exact individual-level transition probabilities.

## 2) Decomposition framework

Let $P_{at}$ denote the female population at age $a$ in year $t$, $m_{at}$ the proportion currently married, and $f_{nat}$ the fertility rate among nonmarried women. Within the married population, let $s_{ajt}$ denote the proportion of women in parity group $j$, and $f_{ajt}$ the corresponding birth rate. The total number of births in year $t$ is expressed as

$$B_t = \sum_{a} P_{at} \left[ m_{at} \sum_{j} s_{ajt} f_{ajt} + (1 - m_{at}) f_{nat} \right].$$

In the principal parity-specific specification, $j \in \{0,1,2+\}$, representing married women with no children, one child, and two or more children, respectively. The corresponding rates represent first, second, and third-or-higher-order marital fertility. The aggregate marital fertility rate is therefore defined as $f_{mat} = \sum_j s_{ajt} f_{ajt}$. The total fertility rate for the study age range is expressed as

$$TFR_t = \sum_a n_a \left[ m_{at} \sum_j s_{ajt} f_{ajt} + (1 - m_{at}) f_{nat} \right],$$

where $n_a$ denotes the width of the age interval. The analysis employs three specifications:

| Specification | Marital fertility factors |
| --- | --- |
| Aggregate model | Overall marital fertility |
| Three-group parity model | First, second, and third-or-higher-order fertility |
| Four-group parity model | First, second, third, and fourth-or-higher-order fertility |

The aggregate model provides a framework comparable to conventional decompositions of fertility change. The three-group parity model constitutes the principal specification for examining the transmission of timing effects across successive birth orders. The four-group specification is used as an additional check. Two decomposition methods are applied: First, following the fixed-factor approach used in the Korean demographic literature, the contribution of factor $k$ is defined as

$$D_k = F(\boldsymbol{x}^1) - F\left(x_k^0, \boldsymbol{x}_{-k}^1\right),$$

where superscripts $0$ and $1$ denote the initial and terminal periods, respectively. This method evaluates the difference between the observed terminal outcome and a counterfactual outcome in which only the selected factor is fixed at its initial value. Because the interactions between factors are not fully allocated, the sum of contributions may differ from the observed change. The residual is defined as $R = \Delta F - \sum_k D_k$. Second, exact Shapley decomposition is employed. Let $v(S)$ denote the counterfactual outcome obtained when factors belonging to subset $S$ take their terminal values and the remaining factors take their initial values. The Shapley contribution of factor $k$ is

$$\phi_k = \sum_{S \subseteq N \setminus \{k\}} \frac{|S|!\,(|N| - |S| - 1)!}{|N|!} [v(S \cup \{k\}) - v(S)],$$

where $N$ denotes the complete set of decomposition factors. The Shapley contributions satisfy the exact additivity property $\sum_k \phi_k = \Delta F$. The parity composition vector is treated as a single factor so that its elements continue to sum to one in all counterfactual populations. When a conditional rate or composition is undefined because its population at risk is empty, the corresponding observed value from the other endpoint is used. If the risk set is empty at both endpoints, the rate is set to zero; if both married populations are empty, a common default parity composition is assigned. These conventions preserve the observed endpoint identities. Shapley decomposition is employed here to distinguish the allocation of interactions from the interpretation of fertility rates. It is not intended as an adjustment for tempo effects.

### 3) Tempo effects and duration composition

The conventional discussion of fertility tempo effects focuses primarily on the distortion of period fertility measures during changes in the timing of childbearing. Bongaarts and Feeney (1998) proposed a birth-order-specific adjustment of the form $TFR_i^* = TFR_i/(1 - r_i)$, where $r_i$ denotes the annual change in the period mean age at birth of order $i$, under the assumptions of their adjustment method. Hirosima (2010), however, emphasized that changes in cohort fertility quantum can also influence observed period timing through changes in cohort composition. Hence, observed changes in the period mean age do not necessarily represent changes in cohort timing alone. The present study focuses on a related but distinct interpretive problem. Consider an age- and parity-specific fertility rate expressed as

$$f_j(a,t) = \sum_d w_j(d \mid a,t) h_j(a,d,t),$$

where $d$ denotes elapsed time since the relevant preceding demographic event, $w_j(d \mid a,t)$ denotes the duration composition of the corresponding risk population, and $h_j(a,d,t)$ denotes the duration-specific fertility rate. When considering first births within marriage, the preceding event is marriage. For second and subsequent births, it is the relevant preceding birth. For a grouped higher-parity population, the observed rate additionally combines women of different exact parities. Even when the duration-specific fertility schedule remains unchanged, changes in $w_j(d \mid a, t)$ can alter the observed age- and parity-specific fertility rate. This relationship is important because the conventional decomposition framework treats the observed fertility rate as a factor distinct from marriage or parity composition. Consider two populations that have identical completed parity progression probabilities but different marriage timing schedules. At the same chronological age, women in these populations may have different distributions of marriage duration. Consequently, the age-specific marital fertility rates can differ without a corresponding difference in completed marital fertility.

Disaggregating married women by parity does not necessarily remove this problem. Among women with one child, postponement of first births can alter the distribution of time since first birth. This can influence second-birth rates even when the underlying second-birth progression schedule is unchanged. The study therefore distinguishes:

1. Conventional period tempo distortion during demographic transitions.

2. Timing-induced changes in the duration composition of age- and parity-specific populations, including differences between stationary populations with different event-timing schedules.

The second mechanism is the principal focus of the following simulations. In particular, comparisons between stationary endpoints demonstrate that the interpretive problem need not depend on a continuing increase in the period mean age at childbearing.

### 4) Simulation structure

The simulations employ deterministic artificial cohorts, with 1,000 women entering the modeled population at age 20 each year. Each cohort is observed through age 49. The model excludes mortality, migration, divorce, remarriage, nonmarital fertility, and births beyond the fourth child. The purpose of these assumptions is to isolate the effects of marriage timing, birth timing, and parity progression.

**Figure 1. Simulation structure**

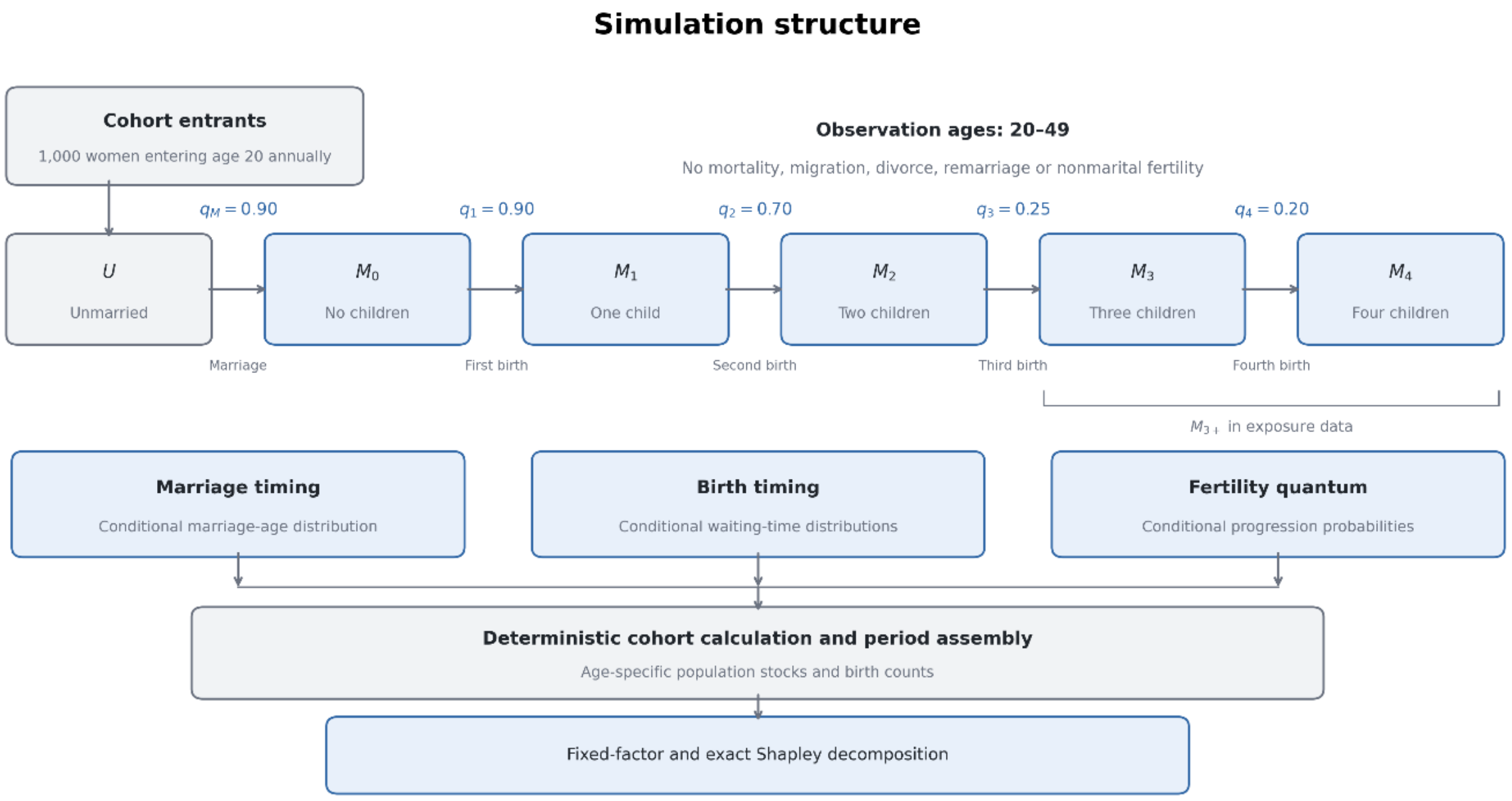

The simulation specifies a probability of marriage, $q_M$, and conditional parity progression probabilities, $q_1, q_2, q_3, q_4$. The reference probabilities are $q_M = 0.90$ and $(q_1, q_2, q_3, q_4) = (0.90,0.70,0.25,0.20)$. In the absence of age-limit truncation, the expected completed fertility among ever-married women is

$$Q_M = q_1 + q_1 q_2 + q_1 q_2 q_3 + q_1 q_2 q_3 q_4.$$

Under the reference specification, $Q_M = 1.719$, and expected completed fertility among all women is $Q = q_M Q_M = 1.5471$. The reference conditional marriage-age distribution consists of a discrete Gaussian-shaped component supported on ages 20–32, with location parameter 27 and scale parameter 2.3. Its probability mass is proportional to $\exp[-(a - 27)^2/(2 \times 2.3^2)]$. A fixed component representing one-thirtieth of marrying women is retained at age 20. Marriage-delay interventions shift the remaining component. Conditional waiting-time distributions between successive events are specified as follows.

**Table 2. Reference waiting-time distributions**

| Waiting time (years) | Marriage to first birth | Previous birth to subsequent birth |
| --- | --- | --- |
| 1 | 0.50 | 0.00 |
| 2 | 0.35 | 0.65 |
| 3 | 0.15 | 0.35 |

The same subsequent-birth waiting-time distribution is initially applied to the second, third, and fourth births. Noninteger timing shifts are implemented by distributing probability mass linearly between adjacent integer ages or waiting times. Marriage ages cannot fall below age 20, and birth waiting times cannot fall below one year.

Let $G_M(a)$ denote the conditional marriage-age distribution, including the fixed early-marriage component, and $g_j(d)$ the conditional waiting-time distribution for birth order $j$. The expected marriage and birth masses are obtained by discrete convolution:

$$
\begin{gathered}
b_0(a) = q_M G_M(a), \\
b_j(a) = q_j \sum_d b_{j-1}(a-d) g_j(d), \quad j = 1, \ldots, 4.
\end{gathered}
$$

These masses are calculated deterministically rather than through random sampling. Let $H(a)$ denote the cumulative marriage mass through age $a$, and $C_j(a-1)$ the cumulative mass of births of order $j$ before age $a$. The age-specific population stocks used as exposure denominators are defined as

$$
\begin{aligned}
E_U(a) &= 1000[1 - H(a)], \\
E_{M_0}(a) &= 1000[H(a) - C_1(a-1)], \\
E_{M_1}(a) &= 1000[C_1(a-1) - C_2(a-1)], \\
E_{M_2}(a) &= 1000[C_2(a-1) - C_3(a-1)], \\
E_{M_{3+}}(a) &= 1000C_3(a-1).
\end{aligned}
$$

Marriage is assigned at the beginning of the age interval, while births occur at the end of the interval. The resulting exposure measures are population stocks under this discrete-time convention, rather than exact person-years. Period populations are constructed by combining successive cohorts. If $c$ denotes the period index at which a cohort enters age 20, its calendar period at age $a$ is $t = c + (a - 20)$. Changes in marriage timing, birth timing, and progression probabilities are introduced gradually across entering cohorts. The intervention reaches its full magnitude over ten cohort-entry years in most scenarios. In S15, S17, and S18, the corresponding transition lasts eight years. Temporary waiting-time interventions subsequently return to their original schedules over an equally long interval.

The initial comparison period, $t = -1$, represents the reference stationary population. The terminal period, $t = 60$, represents the later stationary population after the intervention and cohort replacement. Completed fertility and parity progression are calculated separately for each cohort using events realized by age 49. Consequently, unchanged input progression probabilities do not automatically imply unchanged realized progression if births are postponed beyond the age limit.

**Table 3. Simulation scenarios**

| Scenario | Intervention |
| --- | --- |
| S0 | No change |
| S1 | Marriage probability decreases by 0.20 |
| S2 | Marriage postponed by 3 years |
| S3 | First through fourth progression probabilities decrease by 0.08, 0.10, 0.05, and 0.03 |
| S4 | First-birth waiting time increases by 2 years |
| S5 | Marriage postponed by 2 years |
| S6 | First-birth waiting time increases by 1.5 years |
| S7 | Second-birth waiting time increases by 2 years |
| S8 | Marriage postponed by 3 years; first-birth waiting time decreases by 0.75 years |
| S9 | First-birth waiting time increases by 2 years; second-birth waiting time decreases by 1 year |
| S10 | Marriage postponed by 3 years; first-birth progression decreases by 0.02 |
| S11 | Marriage postponed by 3 years; second-birth progression decreases by 0.05 |
| S12 | First-birth waiting time increases by 2 years; second-birth progression decreases by 0.08 |
| S13 | First-birth waiting time increases by 2 years; first-birth progression increases by 0.04 |
| S14 | Marriage postponed by 2 years; temporary 2-year increase in first-birth waiting time |
| S15 | First-birth waiting time gradually increases by 3 years |
| S16 | Marriage postponed by 5 years; first- and second-birth waiting times increase by 5 and 1 years |
| S17 | Temporary increases of 2 and 1 years in first- and second-birth waiting times |
| S18 | Temporary waiting-time increases as in S17; permanent first-birth progression decline of 0.10 |

*Note:* Timing changes refer to distribution-shift parameters. Unspecified parameters remain unchanged. The scenarios are controlled experiments rather than reconstructions of Korean demographic history.

A separate grid experiment combines marriage postponement of zero through five years with first-birth progression reductions of 0, 0.02, 0.05, 0.08, 0.10, 0.15, 0.20, and 0.30, producing 48 parameter combinations.

# 3. Results

## 1) Empirical decomposition of Korean fertility change

**Figure 2. Number of births and total fertility rate in the constructed Korean demographic panel, 2000–2024**

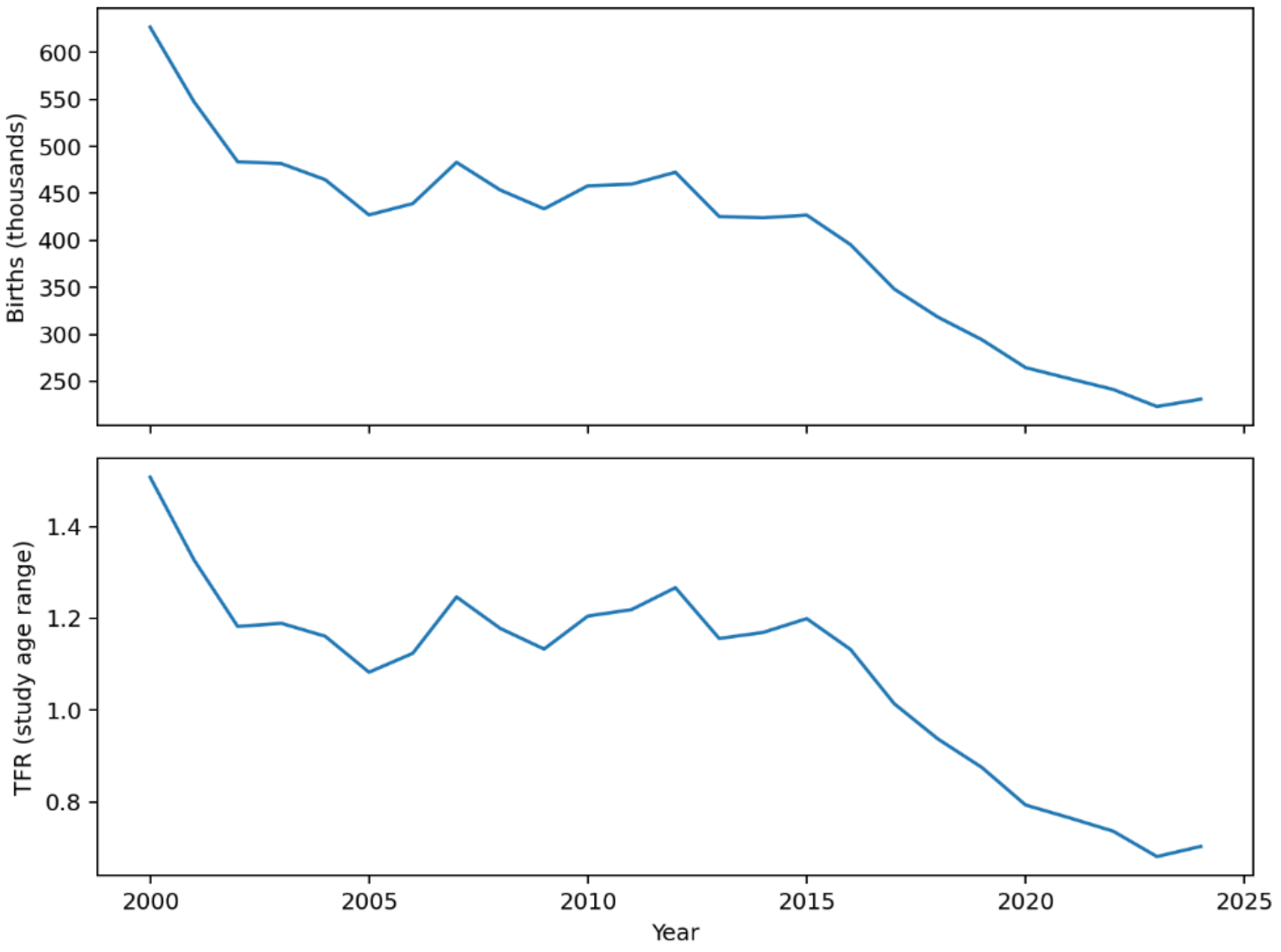

The number of births in the constructed analytical dataset declined from 626,785 in 2000

to 230,973 in 2024. The single-year-age total fertility rate for women aged 20–49 declined from approximately 1.508 to 0.703 during the same period. The corresponding decline was approximately 0.805 using single-year ages and 0.813 using five-year age groups. These values differ from official Korean fertility statistics. Official statistics report total fertility rates of approximately 1.48 in 2000 and 0.75 in 2024, corresponding to a decline of approximately 0.73.

Several differences in data construction must be considered. The present analysis is restricted to women aged 20–49, whereas official fertility statistics conventionally cover ages 15–49. Moreover, the denominator in the present study is based on projected mid-year populations rather than registered resident population statistics. Birth-record exclusions and age aggregation also affect the calculated values. The separate contributions of these differences to the discrepancy were not estimated.

Accordingly, the fertility measures reported here should be interpreted as measures calculated from the constructed analytical dataset rather than exact reproductions of official fertility estimates. The accounting identities for marital and nonmarital births, and for births by order, hold in the analytical panel. The maximum absolute Shapley residual in the empirical decomposition is approximately $2.33 \times 10^{-10}$ births and $3.33 \times 10^{-16}$ for the total fertility rate.

**Table 4. Decomposition of changes in the total fertility rate using aggregate marital fertility**

Five-year age groups; unit: births per woman.

| Period | Method | Proportion married | Marital fertility | Nonmarital fertility | Residual | Total change |
| --- | --- | --- | --- | --- | --- | --- |
| 2000–2005 | Fixed-factor | −0.3249 | −0.0620 | −0.0053 | −0.0444 | −0.4366 |
| | Shapley | −0.3471 | −0.0850 | −0.0044 | 0 | −0.4366 |
| 2005–2012 | Fixed-factor | −0.2818 | +0.4051 | +0.0016 | +0.0712 | +0.1960 |
| | Shapley | −0.2462 | +0.4406 | +0.0017 | 0 | +0.1960 |
| 2012– | Fixed- | −0.0857 | −0.0419 | −0.0057 | −0.0087 | −0.1421 |
| 2016 | factor | | | | | |
| | Shapley | −0.0901 | −0.0465 | −0.0055 | 0 | −0.1421 |
| 2015–2023 | Fixed-factor | −0.3192 | −0.1210 | +0.0061 | −0.0888 | −0.5229 |
| | Shapley | −0.3636 | −0.1642 | +0.0049 | 0 | −0.5229 |
| 2020–2023 | Fixed-factor | −0.1386 | +0.0172 | +0.0103 | +0.0023 | −0.1089 |
| | Shapley | −0.1375 | +0.0191 | +0.0095 | 0 | −0.1089 |
| 2000–2024 | Fixed-factor | −0.9727 | +0.2253 | −0.0029 | −0.0631 | −0.8134 |
| | Shapley | −1.0042 | +0.1934 | −0.0025 | 0 | −0.8134 |

The empirical results provide the motivation for the simulation analysis. During 2005–2012, changes in marital fertility contributed positively to the total fertility rate despite the negative contribution associated with the proportion married. This is broadly consistent with the findings of Lee (2018). During 2015–2023, both the proportion married and marital fertility contributed negatively to the total fertility rate. Although the relative magnitudes differ from those reported by Kye (2026), the present analysis also identifies marital fertility as an important component of fertility change during this period. The difference in relative magnitudes should not be interpreted as a direct contradiction of Kye (2026), because that study additionally employs household labor-income stratification and different data-construction procedures.

Over the full period from 2000 to 2024, both decomposition methods attribute a positive contribution to aggregate marital fertility despite the substantial decline in the total fertility rate. These results raise the question of whether the changes attributed to marital fertility necessarily correspond to changes in completed reproductive behavior.

**Figure 3. Decomposition of changes in the number of births by marital parity**

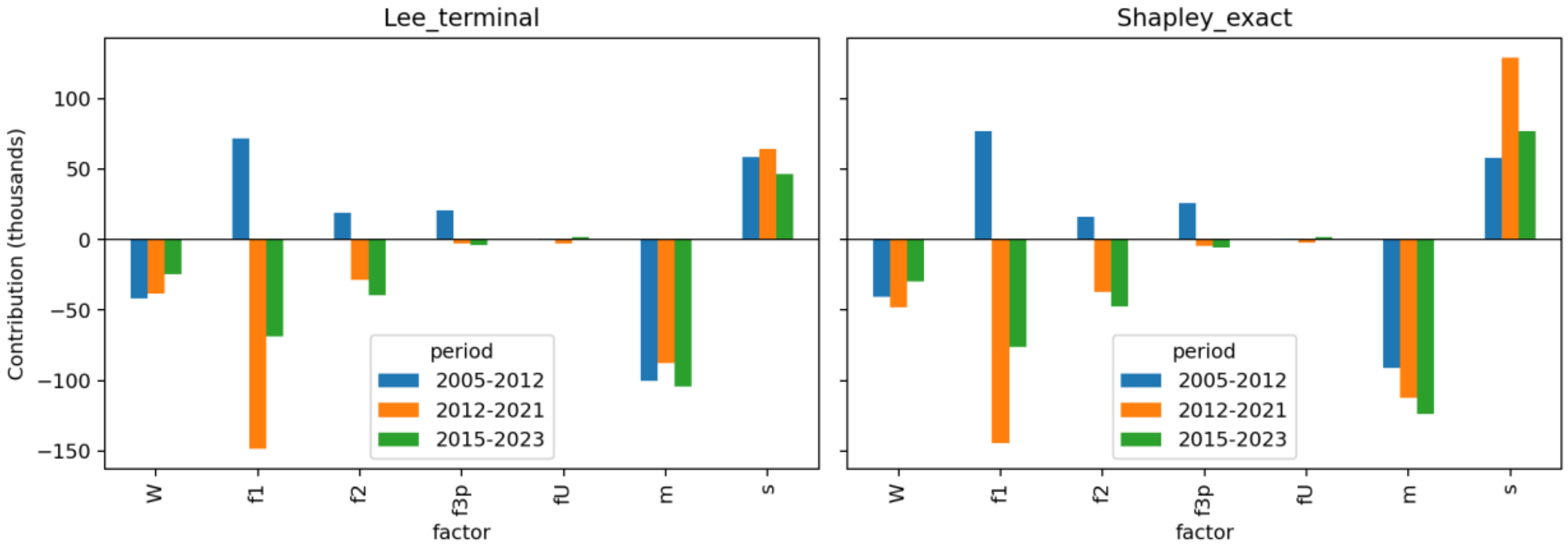

**Table 5. Decomposition of changes in the number of births by marital parity**

Five-year age groups; unit: thousands of births.

| Period | Method | Female population | Proportion married | Parity composition | First birth | Second birth | Third+ birth | Nonmarital | Residual | Total |
|---|---|---|---|---|---|---|---|---|---|---|
| 2005–2012 | Fixed-factor | −41.9 | −100.5 | +58.5 | +71.5 | +18.8 | +21.0 | +0.5 | +17.6 | +45.4 |
| | Shapley | −40.6 | −91.2 | +58.0 | +76.6 | +16.0 | +26.1 | +0.5 | 0 | +45.4 |
| 2012–2021 | Fixed-factor | −38.1 | −87.6 | +64.0 | −148.5 | −28.5 | −2.9 | −2.6 | +24.5 | −219.6 |
| | Shapley | −47.9 | −112.4 | +128.8 | −144.2 | −36.9 | −4.6 | −2.4 | 0 | −219.6 |
| 2015–2023 | Fixed-factor | −24.6 | −104.3 | +46.6 | −68.4 | −39.2 | −3.7 | +2.1 | −12.2 | −203.7 |
| | Shapley | −29.5 | −123.6 | +77.1 | −76.4 | −47.4 | −5.7 | +1.8 | 0 | −203.7 |
| 2000– | Fixed- | −59.8 | −315.7 | +112.9 | −72.7 | −25.7 | +3.5 | −0.9 | −37.4 | −395.8 |
| 2024 | factor | | | | | | | | | |
| | Shapley | −102.0 | −395.9 | +286.0 | −132.6 | −59.7 | +9.2 | −0.9 | 0 | −395.8 |

The parity-specific decomposition provides additional insights. During 2012–2021, changes in the marital parity composition made a positive contribution to the number of births, whereas first- and second-birth fertility made substantial negative contributions. A similar pattern is observed for 2015–2023. These findings are broadly consistent with the distinction emphasized by Lee (2023) between changes in the composition of married women by parity and changes in fertility rates within individual parity groups. The comparison between fixed-factor and Shapley decomposition also demonstrates that interaction allocation can matter quantitatively. For example, over 2000–2024, the contribution of marital parity composition is approximately 112,898 births under fixed-factor decomposition and 286,008 births under exact Shapley decomposition. Nevertheless, even after interactions have been allocated, a separate interpretive question remains: whether the contributions attributed to conditional fertility rates necessarily reflect changes in the underlying probability of progressing to another birth. The empirical results alone cannot answer this question because marriage duration and time since the preceding birth are not included in the constructed analytical panel.

## 2) Simulation results

**Figure 4. Period birth counts under selected simulation scenarios**

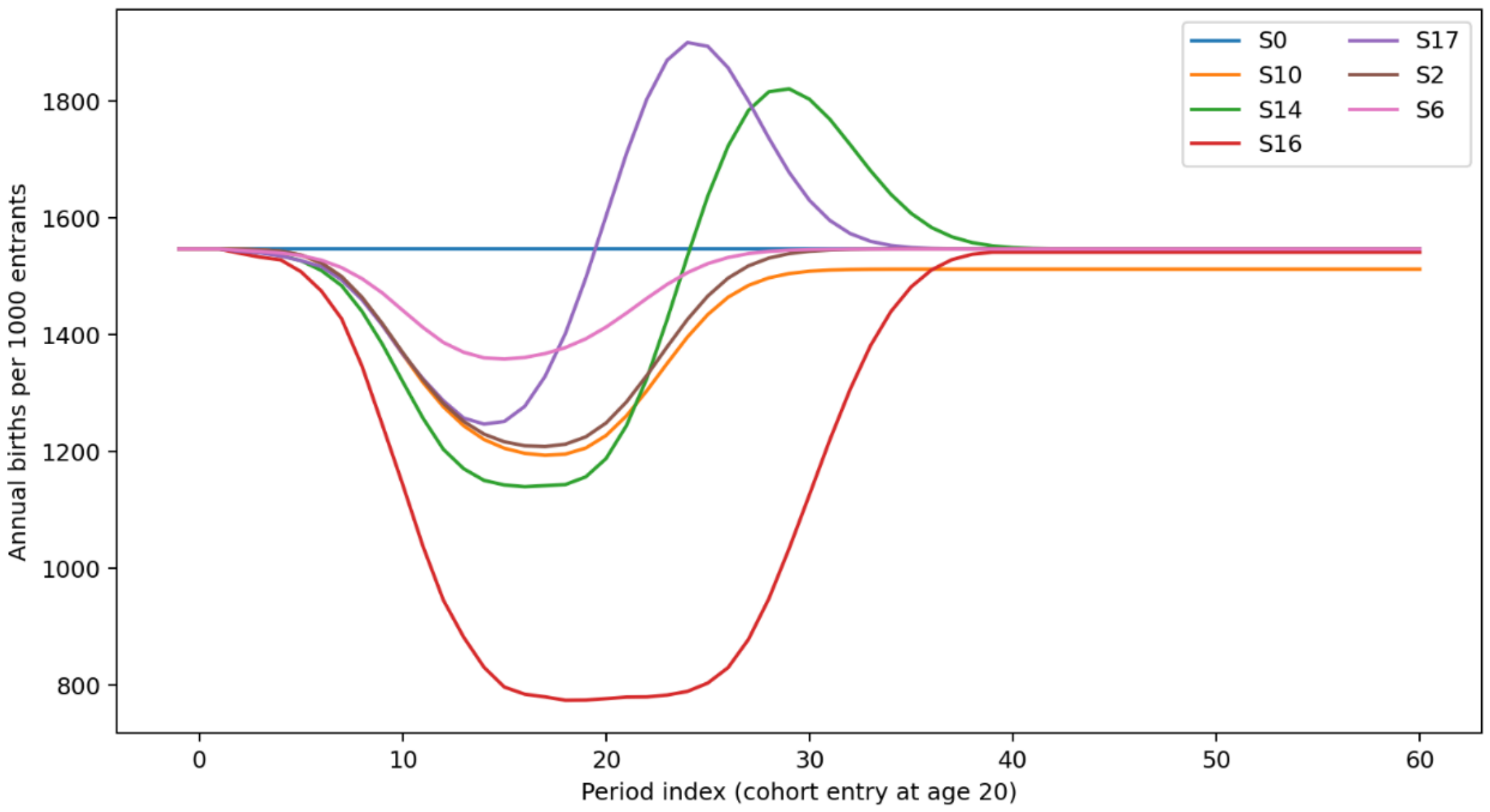

The artificial cohort simulations distinguish changes in timing from changes in completed fertility. Under the nine scenarios designated as pure timing interventions, the maximum absolute change in realized completed fertility among all women was approximately $4.44 \times 10^{-16}$. Completed fertility was therefore unchanged to numerical precision. Figure 4 also illustrates the distinction between temporary period effects and permanent changes in completed fertility. S14 combines permanent marriage postponement with a temporary first-birth delay. S17 temporarily lengthens both first- and second-birth waiting times before restoring the original schedules. Both scenarios eventually return to the reference level of annual births. By contrast, the large postponement in S16 shifts some births beyond age 49. Consequently, realized completed fertility declines by approximately 0.00532 births per woman despite unchanged input progression probabilities. The following tables present the decomposition results for the principal stationary comparisons.

**Table 6. Simulation results: aggregate marital fertility**

Unit: births per 1,000 annual cohort entrants.

| Scenario | Method | Female population | Proportion married | Marital fertility | Nonmarital fertility | Sum | Residual | Total change |
|---|---|---|---|---|---|---|---|---|
| S2 | Fixed-factor | 0 | −516.98 | +595.26 | 0 | +78.28 | −78.28 | 0 |
| | Shapley | 0 | −556.12 | +556.12 | 0 | 0 | 0 | 0 |
| S4 | Fixed-factor | 0 | 0 | 0 | 0 | 0 | 0 | 0 |
| | Shapley | 0 | 0 | 0 | 0 | 0 | 0 | 0 |

S2 reproduces the previously recognized interpretive problem concerning age-specific marital fertility. Marriage is postponed by three years, while all progression probabilities and conditional birth waiting-time distributions remain unchanged. Moreover, completed marital fertility is unchanged. Nevertheless, fixed-factor decomposition attributes a positive contribution of 595.26 births to marital fertility. The corresponding Shapley contribution is 556.12 births. Under Shapley decomposition, the positive marital fertility contribution exactly offsets the negative contribution associated with the proportion married. These findings illustrate that changes in marriage timing can generate a substantial contribution attributed to marital fertility even when the eventual number of births among married women remains unchanged. Under S4, first births are postponed while marriage timing and completed fertility are unchanged. In the aggregate model, marital fertility is the only changing factor relevant to the birth-count identity. Its contribution is therefore equal to the total change in births, which is zero between the two stationary endpoints. This result follows from the structure of the accounting identity.

**Table 7. Simulation results: complete parity-specific decomposition**

Unit: births per 1,000 annual cohort entrants.

| Scenario | Method | Female population | Proportion married | Parity composition | First birth | Second birth | Third+ birth | Nonmarital | Sum | Residual | Total |
|---|---|---|---|---|---|---|---|---|---|---|---|
| S5 | Fixed-factor | 0 | −366.83 | +224.31 | +49.89 | +131.52 | +56.98 | 0 | +95.88 | −95.88 | 0 |
| | Shapley | 0 | −383.04 | +206.95 | +9.27 | +109.40 | +57.41 | 0 | 0 | 0 | 0 |
| S6 | Fixed-factor | 0 | 0 | +147.34 | −346.46 | +97.51 | +44.85 | 0 | −56.77 | +56.77 | 0 |
| | Shapley | 0 | 0 | +175.72 | −306.91 | +85.41 | +45.78 | 0 | 0 | 0 | 0 |
| S7 | Fixed-factor | 0 | 0 | +86.03 | 0 | −191.84 | +59.29 | 0 | −46.52 | +46.52 | 0 |
| | Shapley | 0 | 0 | +109.29 | 0 | −170.67 | +61.37 | 0 | 0 | 0 | 0 |
| S10 | Fixed-factor | 0 | −505.49 | +315.47 | +89.01 | +202.94 | +79.82 | 0 | +181.76 | −216.14 | −34.38 |
| | Shapley | 0 | −547.99 | +282.25 | −7.27 | +157.24 | +81.39 | 0 | −34.38 | 0 | −34.38 |
| S12 | Fixed-factor | 0 | 0 | +199.24 | −457.01 | +41.44 | +52.51 | 0 | −163.83 | +79.59 | −84.24 |
| | Shapley | 0 | 0 | +239.03 | −393.81 | +12.55 | +57.99 | 0 | −84.24 | 0 | −84.24 |

*Note:* Values are rounded. The contributions compare the reference period $t = -1$ and the terminal stationary period $t = 60$.

S5 demonstrates that the previously recognized problem of aggregate marital fertility can persist when marital fertility is disaggregated by parity. More importantly, S6 examines the transmission of timing changes across successive birth orders. In this scenario, the waiting time from marriage to first birth is increased by 1.5 years. Neither the progression probabilities nor the conditional waiting-time distributions for subsequent births are changed. Nevertheless, both decomposition methods assign positive contributions to second- and third-or-higher-order fertility.

**Figure 5. Scenario S6: Complete Shapley decomposition**

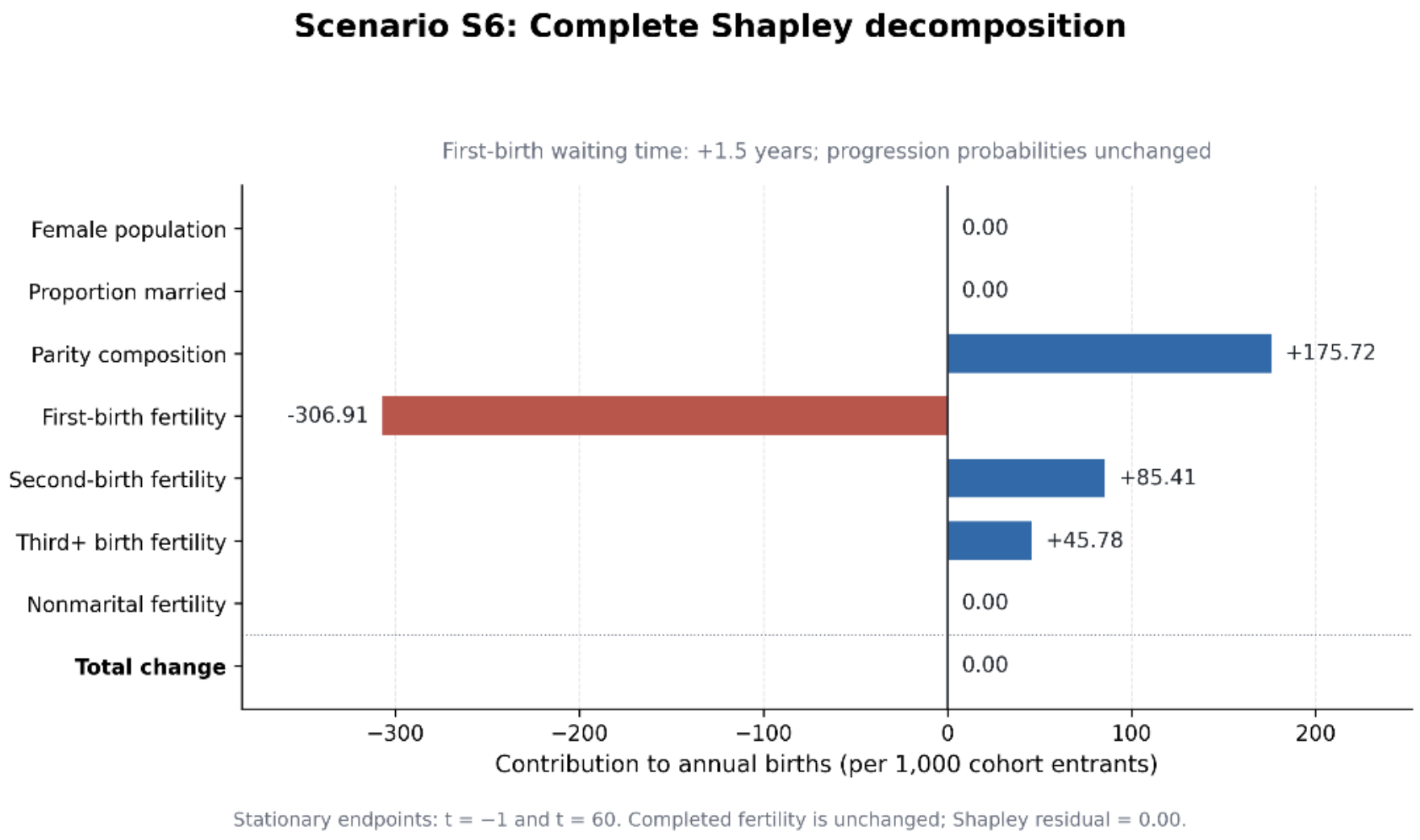

Under exact Shapley decomposition, the contribution of first-birth fertility is −306.91 births, while parity composition contributes +175.72 births. The contributions attributed to second- and third-or-higher-order fertility are +85.41 and +45.78 births, respectively. The sum of these contributions is zero, consistent with unchanged total completed fertility. The positive subsequent-birth contributions should not be interpreted as evidence of increased second- or higher-order parity progression. All corresponding completed progression measures remain unchanged in this simulation. A similar pattern is observed in S7. Postponement of the second birth produces a positive contribution attributed to third-or-higher-order marital fertility, without a change in the corresponding completed progression measure. For the grouped third-or-higher-order rate, the relevant cohort comparator is the expected number of subsequent births conditional on reaching the second birth, rather than the third-birth progression probability alone. The results demonstrate that the timing of a preceding event can affect the contribution attributed to a subsequent conditional fertility rate, even after women have been classified according to their number of children. A stronger example is provided by S12. In this scenario, the waiting time to the first birth increases by two years, while the second-birth progression probability declines by 0.08, from 0.70 to 0.62. Despite this decline, the contribution attributed to second-birth fertility is +41.44 births under fixed-factor decomposition and +12.55 births under Shapley decomposition.

Consequently, a positive contribution attributed to a conditional fertility rate can coexist with a decline in the corresponding cohort progression probability. This discrepancy is not a failure of the mathematical decomposition. Rather, it reflects the distinction between the period conditional fertility rate and completed parity progression.

### 3) Interaction allocation and additional simulations

The results of S10 illustrate the additional role of interaction allocation. Under this scenario, first-birth progression declines while marriage is postponed. The contribution of first-birth fertility is positive under fixed-factor decomposition but negative under Shapley decomposition. Shapley decomposition can therefore alter the sign of a contribution in some cases. The results of S6, S7, and S12 nevertheless demonstrate that exact interaction allocation does not generally resolve the timing-related interpretive problem.

**Figure 6. First-birth fertility contributions under changes in marriage timing and first-birth progression**

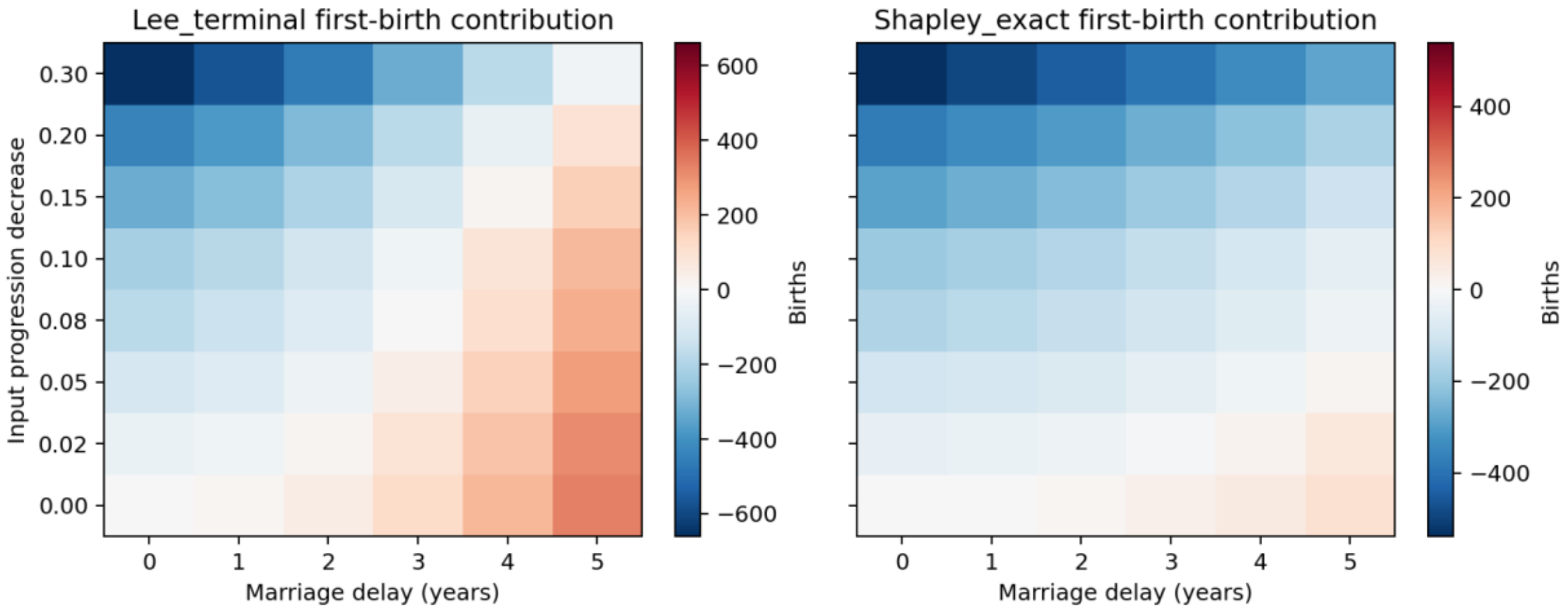

Of the 48 parameter combinations examined in the grid experiment, 42 involve an actual decline in realized first-birth progression. Among these 42 combinations, 14 produce positive first-birth fertility contributions under fixed-factor decomposition. Three produce positive contributions under exact Shapley decomposition, all of which are also positive under the fixed-factor method. For example, when marriage is postponed by five years and the first-birth progression probability declines by 0.02, completed marital fertility decreases by 0.0382 births per married woman. Nevertheless, first-birth fertility contributes positively by 310.35 births under fixed-factor decomposition and 54.80 births under Shapley decomposition.

Additional sensitivity experiments using three marriage-age distribution scales and three waiting-time specifications confirm that the magnitudes and signs of individual contributions may vary. For example, in modified versions of S12 with a first-birth delay of 1.5 years, all nine specifications yield negative Shapley second-birth contributions, whereas both positive and negative contributions occur when the delay is two or three years. These additional experiments nevertheless provide further counterexamples to interpreting period rate contributions as necessarily corresponding to changes in completed fertility. Exploratory simulations calibrated to Korean demographic profiles were also conducted. The initial stationary models substantially overestimated marital births. Alternative specifications constrained the birth-order totals to their observed values but produced larger discrepancies in the marital and parity population shares. These calibrated simulations were therefore not used as primary evidence. The central argument relies on the empirical decomposition as motivation and on the controlled artificial cohorts as demonstrations of the proposed mechanisms.

## 4. Discussion and Conclusion

The present study revisits a limitation of demographic decomposition analysis arising from changes in the timing of demographic events. Its principal concern is not the mathematical validity of decomposition, but the demographic interpretation of contributions attributed to conditional fertility rates. The empirical analysis of Korean fertility demonstrates that the proportion married, marital fertility, and the composition of married women by number of children have made substantial contributions to changes in fertility and the number of births. However, the empirical decomposition cannot determine whether the contributions attributed to marital fertility reflect changes in completed reproductive behavior, changes in the timing of preceding events, or some combination of these mechanisms. The controlled simulations provide a basis for examining this issue: First, consistent with the earlier observations of Hirosima (2001, 2010), changes in marriage timing can influence age-specific marital fertility contributions despite unchanged completed marital fertility. Second, the same conditional-event problem can extend to parity-specific marital fertility. Changes in the timing of preceding births can generate contributions attributed to subsequent birth-order-specific fertility rates even when the corresponding completed progression measures remain unchanged. Third, under some circumstances, the contribution attributed to a conditional fertility rate can have the opposite sign to the change in the corresponding completed cohort progression probability.

These findings have implications for the interpretation of decomposition results. Separating married women by the number of children already born is informative, but it does not necessarily remove changes in duration composition within each parity group. Likewise, exact Shapley decomposition ensures that interactions are allocated and contributions sum to the observed change. It does not, by itself, distinguish changes in duration composition from changes in completed fertility. The present findings should not be interpreted as showing that the empirical decompositions presented by Lee (2018, 2019, 2023) or Kye (2026) are mathematically incorrect. Their results describe important components of observed period fertility change. The concern raised here arises when these contributions are interpreted as independent changes in reproductive behavior beyond what the accounting framework directly establishes. Several limitations should be acknowledged. The annual population stocks used in the empirical analysis are estimated from census benchmarks and intercensal projection procedures. In particular, the childless married population is subject to uncertainty arising from the treatment of remarriage, and post-2020 population compositions were estimated without subsequent census correction. Moreover, the empirical panel does not explicitly distinguish women according to marriage duration or time since the preceding birth. The existence, direction, and magnitude of historical timing-related effects in Korean fertility cannot therefore be identified from the empirical decomposition alone. The artificial cohort model also excludes several demographic transitions that occur in actual populations. The purpose of these simulations is to demonstrate the possibility of interpretive discrepancies rather than to estimate their prevalence or magnitude in Korea. A more comprehensive approach would require a demographic framework that explicitly incorporates the duration since preceding events, the accumulation of population stocks, and the distinction between changes in event timing and changes in completed progression. Developing such a framework remains a subject for future research.

The limited conclusion of the present study is that mathematical additivity and greater factor disaggregation do not, by themselves, guarantee the validity of behavioral interpretations of demographic decomposition results. Changes in the timing of demographic events must also be considered when interpreting contributions attributed to conditional fertility rates.

## Acknowledgments

I would like to express my sincere gratitude to the many demographers and researchers around the world who have introduced, developed, and applied decomposition methods to the study of demographic change. The methodological questions discussed in this preprint have been made possible by the substantial body of research that these scholars have developed over many decades. I am particularly grateful for the intellectual inspiration I have received from the studies of Chulhee Lee, Bongoh Kye, Sam Hyun Yoo, and Seulki Choi. The work of Lee (2019), which I encountered approximately four years ago before entering university, was an important starting point for my interest in demographic decomposition. His subsequent study, Lee (2023), also provided substantial inspiration for the construction of the demographic dataset used in this research. I am grateful to the researchers and specialists from whom I have sought advice while continuing to study these methodological questions. The present research is part of an ongoing personal effort to better understand, develop, and contribute to the methodological foundations of demographic analysis. All interpretations and any remaining errors are my own.

## Contact Me:

For questions, comments, corrections, or suggestions about this preprint, I would be very happy to hear from readers.

**Email:** ngc1275@naver.com

## Note on English and AI Assistance:

English is not my first language, and I am still developing my academic writing skills in English. In preparing this preprint, I used AI tools to assist with English translation.